\documentclass[11pt,a4paper]{article}
\usepackage[margin=15mm]{geometry}
\usepackage[T1]{fontenc}
\usepackage[utf8]{inputenc}
\usepackage{newtxtext}
\usepackage{lmodern}

\usepackage{amsmath,amssymb,mathtools}
\usepackage{graphicx,booktabs,array,float}
\usepackage[font=small,labelfont=bf,labelsep=period]{caption}
\usepackage{microtype}
\usepackage{pdfrender}
\usepackage[numbers,sort&compress,super]{natbib}
\usepackage{placeins}
\usepackage{xurl}
\usepackage[hidelinks,pdfencoding=auto]{hyperref}
\usepackage{bookmark}
\hypersetup{
  pdftitle={Probing hidden angular momentum reservoirs in neutron stars through glitch histories},
  pdfauthor={Pei-Xin Zhu, Xiao-Ping Zheng, Qian Zhang, Quan Cheng, Chenghui Niu, Yuzhu Cui},
  pdflang={en},
  pdfdisplaydoctitle=true
}
\title{Probing hidden angular momentum reservoirs\\
       in neutron stars through glitch histories}
\author{%
  Pei-Xin~Zhu\textsuperscript{1},
  Xiao-Ping~Zheng\textsuperscript{2,*},
  Qian~Zhang\textsuperscript{1},
  Quan~Cheng\textsuperscript{2},
  Chenghui~Niu\textsuperscript{2}
  and Yuzhu~Cui\textsuperscript{2}}
\date{}
\makeatletter
\renewcommand{\maketitle}{%
  \begingroup
  \centering
  {\LARGE\bfseries \@title\par}
  \vspace{10pt}
  {\large\@author\par}
  \vspace{7pt}
  {\small\itshape
   \textsuperscript{1}School of Physics, Huazhong University of Science and Technology,\\
   Wuhan 430074, People's Republic of China\par
   \vspace{3pt}
   \textsuperscript{2}Laboratory for Compact Object Astrophysics and AstroSpace Technology,\\
   Institute of Astrophysics, Central China Normal University, Wuhan 430079, China\par}
  \vspace{5pt}
  {\small\textsuperscript{*}Corresponding author\quad
   Xiao-Ping Zheng (\href{mailto:zhxp@ccnu.edu.cn}{zhxp@ccnu.edu.cn})\par}
  \endgroup
  \vspace{10pt}}
\makeatother

\begin{document}
\pdfbookmark[0]{Probing hidden angular momentum reservoirs in neutron stars through glitch histories}{article}
\maketitle

\textbf{Pulsar glitches are sudden increases in a neutron star's rotation rate. These events are thought to draw angular momentum from an internal superfluid reservoir\cite{anderson1975pulsar,alpar1984vortexa}. The long-term glitch activity constrains the mean rate of angular momentum transfer\cite{link1999pulsar}, whereas the largest observed glitch sets a lower bound on the reservoir's storage capacity\cite{pizzochero2011angular,pizzochero2017}. Neither diagnostic retains the order and spacing of individual glitches. Here we extend both approaches using glitch histories and show that the tighter constraint on stellar mass comes from replenishment in some pulsars and from storage in others. Under a common trigger level and loading law, the relation between glitch size and the subsequent waiting time sets a lower bound on the reservoir's response to stellar spin-down. Separately, we track the cumulative balance between angular momentum gained and released to determine the minimum storage capacity under a specified loading history. Each stellar model must meet both requirements at the same mass. In all twelve reference models, storage sets the upper mass limit for PSR~J0537$-$6910 and replenishment for PSR~J1341$-$6220. At the central mass inferred from the orbit of PSR~J1906+0746\cite{j1906_2026}, six reference models store too little angular momentum to explain its permanent spin-up. Glitch histories can therefore probe properties of neutron-star superfluids that are difficult to infer from masses and radii alone.}

A model of a pulsar's interior may account for each glitch in isolation yet fail to sustain the observed sequence. As a neutron star spins down, the pinning of quantized vortices can keep part of its neutron superfluid rotating faster than the crust. A sudden outward movement of vortices can transfer angular momentum to the crust and the matter coupled to it, producing a glitch. The angular momentum available for the next glitch depends on how much remains in the reservoir and how much accumulates between events.

Glitch activity measures the cumulative spin-up due to glitches per unit time\cite{fuentes2017glitch,montoli2021statistical}. Comparing this rate with the secular spin-down rate constrains the long-term response of the reservoir\cite{link1999pulsar}. The largest observed glitch sets a lower bound on how much angular momentum the reservoir must store\cite{pizzochero2011angular,pizzochero2017,montoli2020role}. Neither summary records the order of the glitches or how the size of one release relates to the time until the next. Two records with the same mean angular-momentum transfer rate and largest release can require different capacities if large glitches occur in quick succession in one record and are widely spaced in the other.

\begin{figure}[H]
\centering
\includegraphics[width=\linewidth]{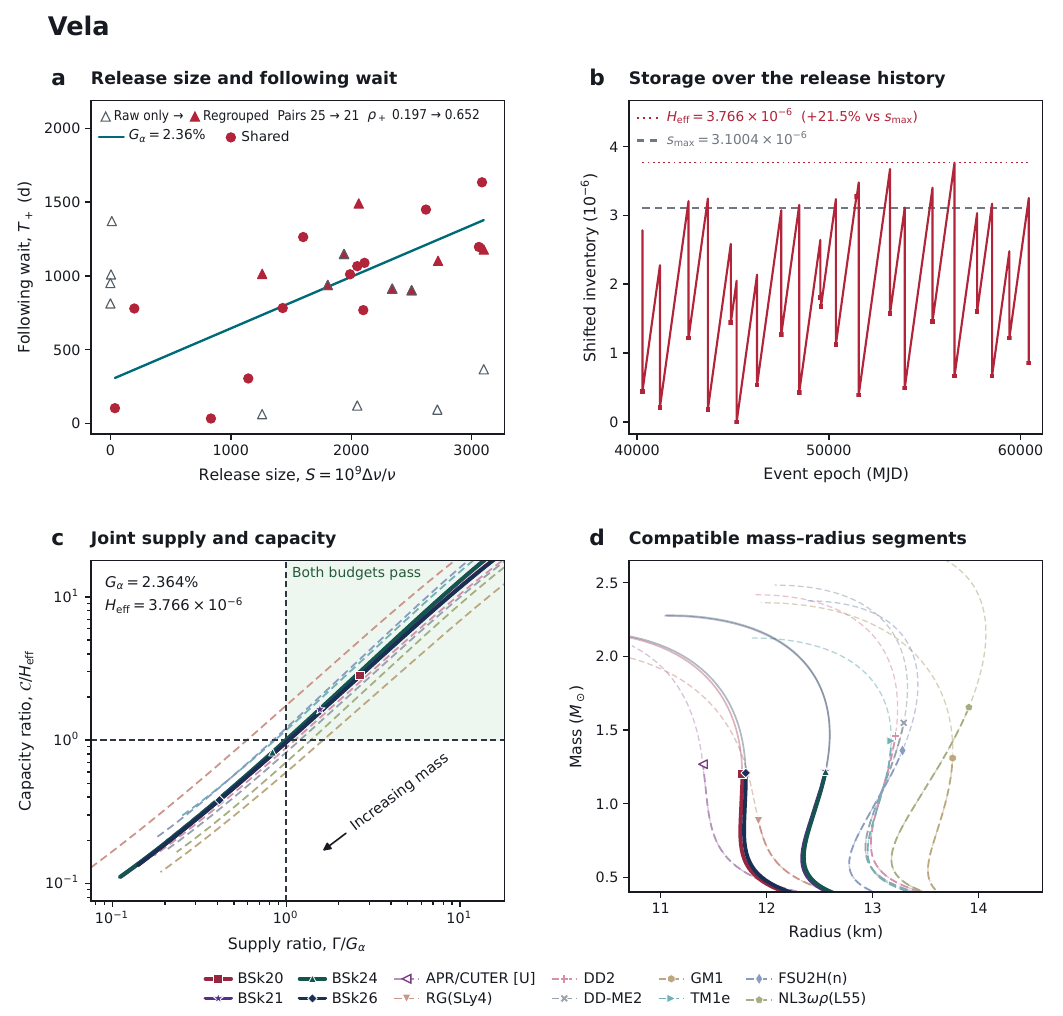}
\caption{\textbf{The Vela glitch record constrains replenishment and storage in the same stellar model.}
\textbf{a}, Release size and time to the next glitch before and after four mergers. Filled red circles mark 13 shared pairs, open triangles 12 original-only pairs and filled red triangles eight regrouped pairs. The ordinary least-squares (OLS) line fits all 21 selected pairs. Its slope gives a loading-response requirement $G_\alpha=2.36\%$ under the restoration assumptions in Methods.
\textbf{b}, For cycle-mean loading, the red dotted line marks the inventory span, $H_{\rm eff}=3.766\times10^{-6}$. The grey dashed line marks the largest selected release, $s_{\max}=3.1004\times10^{-6}$. The span exceeds it by 21.5\%. An arbitrary offset sets the inventory minimum to zero.
\textbf{c}, Each curve traces a mass sequence for one equation of state (EOS). The arrow beside the words ``Increasing mass'' indicates the direction along each sequence. In the green upper-right region both budget ratios reach or exceed unity, satisfying the requirements from \textbf{a} and \textbf{b}. Dark solid curves trace the four BSk sequences. Filled squares, stars, triangles and diamonds identify sampled masses on BSk20, BSk21, BSk24 and BSk26, respectively. The eight lighter dashed curves use the transferred BSk21 response.
\textbf{d}, Along each mass--radius sequence, the heavier segment satisfies both requirements. The faint continuation fails at least one of them. Symbols mark directly refined upper compatible masses. APR/CUTER [U] uses the optimistic upper-support prescription. All sequences use the reference pinning prescription, $\beta_{\rm pin}=3$.}
\label{fig:vela}
\end{figure}

We use the glitch histories of nine pulsars to ask whether replenishment or storage sets the tighter upper bound on stellar mass. If the relation between release size and time to the next glitch reflects a return to a common trigger level under a shared loading law, its dependence on glitch size constrains replenishment. Separately, we track the balance of loading and release to determine the minimum storage needed for a specified loading history. For each equation of state (EOS) and reservoir prescription, we require both conditions to hold at the same stellar mass (Fig.~\ref{fig:vela}).

An independent mass measurement makes even a single large glitch a stringent test of storage. In 2026, Vleeschower et al.\ reported a Vela-sized glitch in the relativistic binary pulsar PSR~J1906+0746 and refined the pulsar's mass estimate using more than 18 years of timing data\cite{j1906_2026}. The permanent spin-up sets a lower bound on the reservoir's capacity, while orbital timing constrains the stellar mass at which this bound must be met (Fig.~\ref{fig:massanchor}). For a given reservoir prescription, combining these measurements further restricts the allowed mass--radius pairs and tests which candidate equations of state are compatible with both observations.

\clearpage
\clearpage

\subsection*{Replenishment from waiting times}
\pdfbookmark[1]{Replenishment from waiting times}{replenishment}

In PSR~J0537$-$6910, larger glitches tend to be followed by longer waits\cite{middleditch2006predicting,antonopoulou2018pulsar,ho2020return}. Stochastic triggering can weaken this association\cite{fulgenzi2017radio,melatos2018size}, and its measured strength depends on how small glitches are treated\cite{fuentes2019glitch}. In Vela, for example, a small glitch occurred 120 days after a large one. Treating the two as a single release gives a wait of about 1,490 days from their size-weighted epoch to the next glitch.

Our catalogue contains 221 measured positive glitch sizes from nine selected pulsars. Motivated by observed clustering\cite{zhu2024glitches}, we grouped neighbouring glitches within each monitoring window into effective events, preserving their summed fractional release. For each pulsar, we chose how many events to merge by balancing the Spearman rank correlation $\rho_+$ between size and the following wait against the number of complete pairs (Methods). Across all nine sources, the selected coefficients span 0.647--0.943 and exceed their backward counterparts at the same scales (Extended Data Fig.~\ref{fig:edcorrelation}). For Vela, four mergers increase the forward Spearman coefficient from 0.197 to 0.652 (Fig.~\ref{fig:vela}a). J0537$-$6910 retains a coefficient of 0.940 with no mergers.

Glitch activity measures the mean spin-up rate due to glitches. The slope of the size--waiting-time relation measures the extra wait per unit increase in release size. Under our normalisation, a fractional spin-up $s=\Delta\nu/\nu$ reduces the reservoir inventory by approximately $s$ (Methods). Suppose that after each effective event the reservoir returns to a common trigger level at a positive rate determined solely by its current inventory. If the rate never exceeds $\Gamma d_\infty$, a release larger by $\delta s$ requires at least $\delta s/(\Gamma d_\infty)$ additional seconds. Here $\Gamma$ is the dimensionless loading response and $d_\infty$ is the normalised spin-down drive in $\mathrm{s}^{-1}$. In the unentrained two-component limit, $\Gamma=I_{\rm s}/I_{\rm c}$ (Methods).

We fit $T_+=\alpha S+\beta_{\rm fit}$ by ordinary least squares, with the following wait $T_+$ in days and $S=10^9s$. If the fitted slope represents this return to threshold, the response must satisfy
\begin{equation}
	\Gamma\geq G_\alpha,\qquad
	G_\alpha=\frac{10^{-9}}{86400\,\alpha d_\infty}.
	\label{eq:supply}
\end{equation}
With $d_\infty\simeq|\dot\nu|/\nu$, we obtain $G_\alpha=1.12\%$ for J0537$-$6910 and $2.36\%$ for Vela (Extended Data Table~\ref{tab:diagnostics}).

\subsection*{Storage from the release history}
\pdfbookmark[1]{Storage from the release history}{storage}

A glitch changes the inventory inherited by subsequent events. Under a specified loading history, closely spaced releases can draw down that inventory faster than it is replenished. A reservoir can therefore need more capacity than the largest release alone, even without assuming that any observed event empties it.

Let $h(t)$ denote the normalised angular-momentum inventory and $L(t)$ the cumulative loading. Within the adopted fixed-reference approximation,
$h(t)=h_0+L(t)-\sum_{t_i\leq t}s_i$.
The unknown initial inventory $h_0$ translates this trajectory without changing its width. The smallest fixed capacity that can contain it is
\begin{equation}
 H_{\rm eff}[L]=
 \max_{\mathcal S}\left[
 \max_{t\in\mathcal S}h(t)-\min_{t\in\mathcal S}h(t)
 \right],
 \label{eq:capacity}
\end{equation}
where each disconnected monitoring segment $\mathcal S$ has its own initial inventory. The extrema include the states immediately before and after each event and the window endpoints.

The reference reconstruction uses a constant cycle-mean loading rate within connected observing windows. For Vela, the inventory must span $3.77\times10^{-6}$, about 21\% more than its largest effective release (Fig.~\ref{fig:vela}b). In J0537$-$6910, the two observing windows each retain an independent initial inventory. The larger span, $9.68\times10^{-7}$, exceeds that pulsar's largest release by about 41\% (Extended Data Fig.~\ref{fig:edj0537}b). The nine excesses range from 9.5\% to 40.8\% (Extended Data Table~\ref{tab:diagnostics}). Each measures the additional capacity required by the chronological balance of loading and release under this prescription.

\clearpage
\subsection*{Two requirements on one stellar model}
\pdfbookmark[1]{Two requirements on one stellar model}{joint}

A reservoir can refill fast enough between glitches yet store too little to sustain a cluster of releases. Conversely, ample storage does not guarantee rapid replenishment. A viable stellar model must lie in the region where both requirements are satisfied (Fig.~\ref{fig:vela}c). For each choice of EOS, mass and reservoir prescription, we compute the loading response $\Gamma$ and the available capacity $\mathcal C$ for the same responding system. We express $\mathcal C$ in the inventory units of $H_{\rm eff}$. Compatibility requires
\begin{equation}
 \Gamma\geq G_\alpha,\qquad
 \mathcal C\geq H_{\rm eff}.
 \label{eq:joint}
\end{equation}
Figure~\ref{fig:vela}c shows their intersection. Each point on a model curve represents one stellar mass. Only the part of the curve in the upper-right region meets both requirements at the same mass.

We evaluate twelve EOS backgrounds using relativistic rotational responses and a shared reference vortex-pinning force\cite{seveso2016}. Four BSk backgrounds use their native free-neutron fractions without entrainment in the reference response. The other eight use a transferred BSk21 free-response profile over their declared support (Methods). The resulting limits apply to these specified EOS--reservoir combinations.

For Vela, each stellar model gives a loading-response ratio $\Gamma/G_\alpha$ and a capacity ratio $\mathcal C/H_{\rm eff}$ (Fig.~\ref{fig:vela}c). As mass increases along an EOS sequence, the first ratio to fall below unity determines the upper compatible mass. Capacity sets this boundary for seven of the twelve Vela sequences and replenishment sets it for five. Two sequences reach almost the same point in the mass--radius plane for different reasons. BSk21 reaches its storage limit at $1.219\,M_\odot$ and a radius of $12.55$\,km, whereas BSk24 reaches its replenishment limit at $1.216\,M_\odot$ and $12.56$\,km (Fig.~\ref{fig:vela}d). The endpoint also depends on the EOS and reservoir prescription. For NL3$\omega\rho$(L55), Vela's upper compatible mass is $1.654\,M_\odot$.

Other pulsars distinguish the two limits across the entire model set. Storage sets the upper mass for J0537$-$6910 in all twelve reference backgrounds (Extended Data Fig.~\ref{fig:edj0537}c,d). Replenishment sets the upper mass for J1341$-$6220 in all twelve for the adopted record (Extended Data Fig.~\ref{fig:edj1341}c,d). Across the 108 combinations of nine pulsars and twelve reference models, 64 upper masses are set by replenishment and 44 by storage.

The distinction also has a microphysical interpretation. In our local saturation closure, explicit entrainment cancels from the capacity at fixed pinning force, support and chemical partition, but remains in the loading response (Methods). Changes in these ingredients can therefore affect the two tests differently. Joint compatibility can constrain proposed reservoir prescriptions beyond what either replenishment or storage alone establishes.

\begin{figure}[H]
\centering
\includegraphics[width=\linewidth]{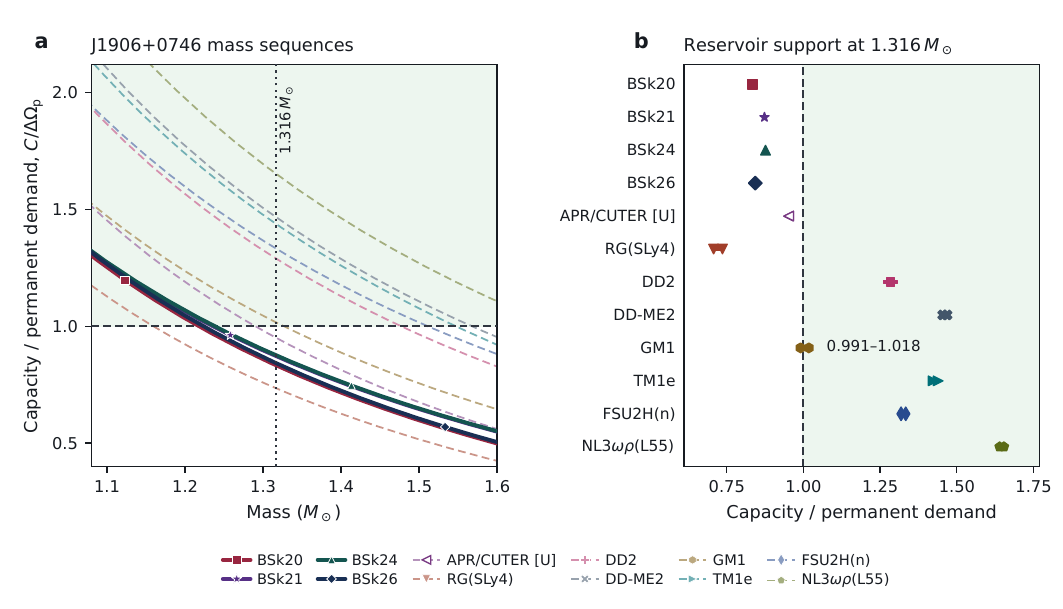}
\caption{\textbf{The orbital-timing mass of J1906+0746 anchors a test of reservoir capacity.}
\textbf{a}, Reservoir capacity divided by the permanent angular-frequency step, $\Delta\Omega_{\rm p}=2.5729\times10^{-4}\,\mathrm{rad\,s^{-1}}$, along each reference EOS--reservoir sequence. The vertical dotted line marks the primary timing mass, $1.316\,M_\odot$. The horizontal dashed line marks unit capacity and shading indicates sufficient storage. Dark solid curves distinguish the four BSk backgrounds from the other eight EOSs (lighter dashed curves). This capacity test uses each target reservoir's phase support directly (Methods).
\textbf{b}, At the primary mass, horizontal intervals show how the capacity ratio varies across the specified active-support prescriptions. Six combinations fall short for all listed supports, five satisfy the demand throughout, and GM1 spans 0.991--1.018. Both panels use $\beta_{\rm pin}=3$. APR/CUTER [U] denotes the optimistic full force-table support and FSU2H(n) the nucleonic branch. We test the alternative timing mass separately (Methods).}
\label{fig:massanchor}
\end{figure}

\subsection*{An independent mass anchors the test}
\pdfbookmark[1]{An independent mass anchors the test}{mass}

For the nine pulsars above, the mass can vary along each EOS sequence. The orbit of J1906+0746 constrains its mass independently of the physics of glitches\cite{lorimer2006,vanleeuwen2015}. In 2026, Vleeschower et al.\ reported a Vela-sized glitch in this pulsar and refined its orbital-timing mass using more than 18 years of observations\cite{j1906_2026}. The fractional spin-up was $5.899(2)\times10^{-6}$, and the primary timing solution gives a pulsar mass of $1.316\pm0.005\,M_\odot$. We use the permanent part of the measured frequency step, $\Delta\nu_{\rm p}=4.0949(9)\times10^{-5}\,\mathrm{Hz}$, to set the storage requirement
\begin{equation}
 C(M)\equiv\Omega_0\mathcal C(M)
 \geq 2\pi\Delta\nu_{\rm p}
 =2.5729\times10^{-4}\,\mathrm{rad\,s^{-1}}.
 \label{eq:j1906}
\end{equation}
In Fig.~\ref{fig:massanchor}a the glitch sets the minimum capacity, and the orbit selects the mass at which to read each curve.

At the primary mass centre, six of the twelve reference combinations fall below the measured step even over their largest adopted active region (Fig.~\ref{fig:massanchor}b). These are BSk20, BSk21, BSk24, BSk26, APR/CUTER and RG(SLy4). Five combinations meet the requirement across their full range of adopted supports (DD2, DD-ME2, TM1e, FSU2H(n) and NL3$\omega\rho$(L55)). For GM1 the capacity-to-demand ratio spans 0.991--1.018, so the choice of active region determines the outcome.

For the six combinations that fall short, choosing a lower mass could increase the predicted capacity but would move the model away from the measured mass. To account for the event at $1.316\,M_\odot$, the reservoir physics would have to change, for example through stronger pinning (Methods). A single large glitch can thus distinguish storage prescriptions in a star.

\clearpage
\subsection*{Implications for superfluid interiors}
\pdfbookmark[1]{Implications for superfluid interiors}{implications}

Glitch histories place demands on both angular-momentum transport and retention. Local vortex avalanches and macroscopic reservoir regulation can coexist: stochastic dynamics may determine an individual release while secular loading influences the recurrence pattern\cite{melatos2008avalanche,warszawski2011gross,melatos2018size}. Our diagnostics provide a way to ask whether a proposed reservoir has both the response and the capacity required by that pattern.

Several physical ingredients can shift the inferred boundaries. Cooling can change the superfluid support\cite{ho2015pinning}; creep can regulate leakage and replenishment\cite{alpar1984vortexa,alpar1989vortex}; entrainment changes the relation between superfluid motion and angular momentum\cite{chamel2012,chamel2017entrainment}; and timescale-dependent coupling changes how internal transfer produces the observed spin-up\cite{ashton2019rotational,graber2018glitch}. The known sensitivity of crustal-reservoir constraints to inertia and entrainment\cite{andersson2012pulsar,chamel2013crustal,piekarewicz2014pulsar,delsate2016giant} makes explicit treatment of these assumptions essential.

A next step is to test whether a complete dynamical description must also reproduce the event sequence and post-glitch recovery with a common triggering and loading history, while respecting independent mass and thermal information.
\FloatBarrier
\begingroup
\setlength{\abovedisplayskip}{6pt plus 1pt minus 1pt}
\setlength{\belowdisplayskip}{6pt plus 1pt minus 1pt}
\setlength{\abovedisplayshortskip}{1pt}
\setlength{\belowdisplayshortskip}{4pt}
\makeatletter
\renewcommand{\section}{\@startsection{section}{1}{\z@}%
  {-2.4ex plus -.3ex minus -.1ex}{1.25ex plus .1ex}%
  {\normalfont\Large\bfseries}}
\renewcommand{\subsection}{\@startsection{subsection}{2}{\z@}%
  {-1.9ex plus -.3ex minus -.15ex}{1.1ex plus .1ex}%
  {\normalfont\large\bfseries}}
\makeatother
\section*{Methods}
\pdfbookmark[0]{Methods}{methods}

\subsection*{Observational records and sample selection}
\pdfbookmark[1]{Observational records and sample selection}{methObservational}

We use a fixed transcription of the Jodrell Bank glitch catalogue\cite{espinoza2011study,basu2022jodrell} with the revisions to J1341$-$6220 described below. The nine pulsars are J0205+6449, J0537$-$6910, J0835$-$4510, J1048$-$5832, J1341$-$6220, J1413$-$6141, J1740$-$3015, J1801$-$2304 and J2229+6114. The input contains 223 entries, including 221 measured positive sizes. Two trailing J1341$-$6220 entries lack measured sizes and are excluded; its complete-size record ends at MJD~57880. The retained revisions for this source\cite{lower2021} are $(t,S)=(54468,313)$, $(54871,307.2)$ and $(55042,1528)$, where $s=\Delta\nu/\nu$ and $S=10^9s$. These replace the corresponding earlier entries\cite{weltevrede2010,yu2013detection} as a set.

J0537$-$6910 has 45 events at MJD~51278--55819 and 20 at MJD~58083--60223, giving 63 complete forward pairs. Epochs remain unchanged, and merging, pairing and inventory reconstruction never bridge the intervening gap. The nine-source sample was fixed after exploring eleven glitch-rich pulsars. J0631+1036 and the Crab pulsar, J0534+2200, were not retained because exceptionally large events dominated their size sequences and the explored relations did not support the effective replenishment interpretation adopted here. This selection does not imply that these two pulsars lack angular-momentum reservoirs.

\subsection*{Effective events and waiting-time fits}
\pdfbookmark[1]{Effective events and waiting-time fits}{methEffective}

Within each monitoring segment, we merge the smallest eligible event with its temporally nearest adjacent event. The merged size is the sum, and the epoch is the size-weighted mean; constituent identifiers and their first and last epochs are retained. In Vela, releases of $S=2050$ and $S=12$ combine to give $S=2062$ at modified Julian date 41192.698, followed by a wait of 1490.30 days. Starting at $k=0$, each source follows this deterministic path until six effective events remain in total. Representations with at least four complete within-segment forward pairs are eligible. We select the scale maximizing $Q_+(k)=\sqrt{m_k-1}\,\rho_+(k)$, where $m_k$ is the number of such pairs and $\rho_+$ is their Spearman coefficient. The backward coefficient is evaluated at the same scale.

At the selected scale, ordinary least squares gives $T_+[\mathrm d]=\alpha S+\beta_{\rm fit}$, with a free intercept. The selected coefficients and nominal correlation probabilities are descriptive; they do not constitute calibration of the full sample- and scale-selection procedure.

\subsection*{Angular-momentum coordinate and loading response}
\pdfbookmark[1]{Angular-momentum coordinate and loading response}{methAngular-momentum}

Let $I_{\rm cor}$ be the corotating inertia of the declared responding system, $J$ its angular momentum, $\Omega_{\rm c}$ the timed angular velocity and $\Omega_0$ a fixed reference. We define
\begin{equation}
h=\frac{J/I_{\rm cor}-\Omega_{\rm c}}{\Omega_0},
\qquad
d_\infty=\frac{|N_{\rm ext}|}{I_{\rm cor}\Omega_0}.
\label{eq:coordinate}
\end{equation}
An impulsive event with negligible external torque gives
$\Delta h_i=-\Delta\Omega_{{\rm c},i}/\Omega_0
=-(2\pi\nu_i/\Omega_0)s_i$.
The fixed analysis adopts $\Delta h_i\simeq-s_i$, requiring $2\pi\nu_i\simeq\Omega_0$. A normalized capacity $\mathcal C$ represents corotation-relative angular momentum $I_{\rm cor}\Omega_0\mathcal C$.

Numerically, we use the retained rounded secular parameters to set $d_\infty\simeq|\dot\nu|/\nu$ in s$^{-1}$ and $d_0=86400|\dot\nu|/\nu$ in d$^{-1}$. Thus $d_0=86400d_\infty$ for the adopted proxies. This substitution is an effective normalization assumption, not an independent torque measurement: exactly pinned spin-down would involve $I_{\rm pin}$ rather than $I_{\rm cor}$. The separately retained, more precise $\Omega_0$ normalizes structural capacities and is not equated numerically with $2\pi$ times the rounded $\nu$.

\subsection*{Conditional constraint from waiting times}
\pdfbookmark[1]{Conditional constraint from waiting times}{methConditional}

For a common pre-event inventory $h_\star$ and a positive autonomous loading rate $r(h)\leq\Gamma d_\infty$, the ideal waiting curve, in seconds, obeys
\begin{equation}
T(s)=\int_{h_\star-s}^{h_\star}\frac{\mathrm dh}{r(h)},
\qquad
T'(s)\geq\frac{1}{\Gamma d_\infty}.
\label{eq:ideal-slope}
\end{equation}
Every secant of the ideal waiting curve obeys this bound. For points on this curve with at least two distinct sizes, the ordinary least-squares slope with a free intercept is the mean of the secant slopes weighted by $(s_i-s_j)^2$ for each pair with $s_i\ne s_j$. Equation~\eqref{eq:supply} then gives
$G_\alpha=10^{-9}/(\alpha d_0)
=10^{-9}\nu/(86400\,\alpha|\dot\nu|)$,
with $\alpha$ in days per unit $S$.

Applying this result to the fitted slope requires the observed effective events to represent such a restoration relation. Variable thresholds, residuals correlated with release size or a different responding system can alter that correspondence. Accordingly, $G_\alpha$ is a conditional physical diagnostic, not a statistical confidence bound. A free fitted intercept does not require the ideal nonlinear waiting curve to have a non-zero intercept.

\subsection*{Prescribed histories and minimum storage}
\pdfbookmark[1]{Prescribed histories and minimum storage}{methPrescribed}

We evaluate equation~\eqref{eq:capacity} at monitoring-window endpoints and immediately before and after every selected event. Disconnected windows have independent initial inventories. Their unknown offsets do not affect the trajectory spans. The reference loading uses a constant cycle-mean rate $q$: the mean effective release divided by the mean complete within-segment following wait. The release mean includes terminal events, whereas the wait mean includes only observed complete intervals; waits are converted to seconds.

The waiting-time and storage calculations are distinct effective descriptions. For the constant-rate history, successive pre-event inventories satisfy $h_{i+1}^{-}-h_i^{-}=qT_i-s_i$. An exact common-threshold trajectory with this rate would require $qT_i=s_i$ in every complete interval. Checking $q\leq\Gamma d_\infty$ does not impose that equality. The joint requirements therefore test structural compatibility of the adopted diagnostics; they do not establish a single common-threshold trajectory. Compatibility of the triggering and loading histories is an additional dynamical closure to test.

Separately, we calculate $H_{\rm min}^{\rm raw}(\Gamma)$, the exact minimum capacity for the unmerged sequence when loading is freely controllable between zero and $\Gamma d_\infty$. For all nine sources, this envelope has reached $s_{\max}^{\rm raw}$ by $\Gamma=G_\alpha$, the reference rates obey $q\leq G_\alpha d_\infty$, and $H_{\rm eff}\geq s_{\max}^{\rm raw}$. These verified dominance conditions reduce the general intersection to equation~\eqref{eq:joint}. The additional storage demand is conditional on the prescribed history, rather than an unrestricted minimum inferred from the event record alone.

\subsection*{Stellar backgrounds and superfluid response}
\pdfbookmark[1]{Stellar backgrounds and superfluid response}{methStellar}

We use the unified BSk20, BSk21, BSk24 and BSk26 backgrounds, including the corrected BSk24/26 fits\cite{potekhin2013,pearson2018,pearson2019erratum}, and eight retained \mbox{CompOSE} implementations\cite{compose2022}: APR/CUTER, RG(SLy4), DD2, DD-ME2, GM1, TM1e, FSU2H(n) and NL3$\omega\rho$(L55). FSU2H(n) denotes the nucleonic branch. We retain the crust supplied with each EOS. APR/CUTER has no identified crust--core boundary in these inputs, so its full retained force support defines an optimistic capacity envelope.

\begin{samepage}
The thermodynamic EOS specifies the equilibrium background; the mobile-neutron response specifies the active component's rotational contribution, including any adopted entrainment. Microscopic calculations incorporating pairing and the periodic lattice motivate keeping these ingredients distinct\cite{almirante2026}. The four BSk calculations use their native free-neutron fractions without entrainment. The other eight backgrounds receive the BSk21 free-response profile as a function of baryon density, restricted to the declared common support.\par
\end{samepage}

\begin{samepage}
We solve the Tolman--Oppenheimer--Volkoff equations and first-order rotational response\cite{hartle1967,hartle1968}. On the same full-matter metric, we calculate $I_{\rm cor}$ and the inertia $I_{\rm pin}$ for fixed local canonical vorticity. The loading~response~is
\begin{equation}
\Gamma=\frac{I_{\rm cor}}{I_{\rm pin}}-1.
\label{eq:response}
\end{equation}
\end{samepage}
In the unentrained two-component limit, $\Gamma=I_{\rm s}/I_{\rm c}$, while the fraction of total inertia is $\Gamma/(1+\Gamma)$. Both the loading response and jump conversion must change if the responding system changes.

\subsection*{Saturated capacity and numerical evaluation}
\pdfbookmark[1]{Saturated capacity and numerical evaluation}{methSaturated}

We use local Magnus--pinning balance for bendable vortices, including the dragging field induced by stored lag. The angular-frequency capacity $C=\Omega_0\mathcal C$ follows from the force-weighted volume and corotation response over the active support. This construction uses the same responding system as equation~\eqref{eq:response} and applies to the adopted local closure, not arbitrary vortex geometries\cite{antonelli2018gr,sourie2017}.

The reference force uses the $\beta_{\rm pin}=3$, $L=5000\,R_{\rm WS}$ nodes of Seveso et al.\cite{seveso2016}, interpolated linearly in density, joined to zero at neutron drip and truncated at the relevant phase and force-table boundaries. Explicit entrainment cancels from this local saturated capacity at fixed force, support and chemical partition, while remaining in the loading response.

Of 1,486 calculated structures, 1,383 meet the retained stable-branch, causality and $M\geq0.15\,M_\odot$ criteria; the lower mass cut is computational. Relative integration tolerances are $2\times10^{-9}$ for sequences and $10^{-10}$ for specified masses and endpoints. Upper endpoints are refined by direct stellar calculations, and table-limited domains are distinguished.

\subsection*{The independently constrained mass of J1906+0746}
\pdfbookmark[1]{The independently constrained mass of J1906+0746}{methThe}

The primary Damour--Deruelle general-relativistic (DDGR) timing solution gives a pulsar mass of $1.316\pm0.005\,M_\odot$. We adopt the measured permanent frequency step $\Delta\nu_{\rm p}=4.0949(9)\times10^{-5}\,\mathrm{Hz}$\cite{j1906_2026}. Equation~\eqref{eq:j1906} tests $C(M)\geq2\pi\Delta\nu_{\rm p}$ using the declared support prescriptions. The mass is independent of glitch-reservoir modelling. The alternative timing solution centred at $1.42\,M_\odot$ is evaluated separately, without combining the mass branches. The existing pinning sensitivity calculations give sufficient capacity for all twelve combinations at both mass centres with $\beta_{\rm pin}=1$, and insufficient capacity for all with the lower force-node envelope. These are alternative deterministic prescriptions, not statistical confidence limits; the six reference failures therefore constrain specified EOS--pinning--support combinations.

\par\endgroup
\par\medskip
\pdfbookmark[0]{Acknowledgments, author contributions and declarations}{declarations}
\begingroup\small
\noindent\textbf{Acknowledgments.}\enspace
We thank the observers who have monitored pulsars for glitches over many years. We are especially grateful to the team that collected and analysed more than 18 years of timing data for PSR~J1906+0746. Their observations revealed the glitch and enabled an independent measurement of the pulsar's mass from its orbit. This work was supported by the National Natural Science Foundation of China (Grant Nos.~12473039 and 12033001).

\par\smallskip
\noindent\textbf{Author contributions.}\enspace
Pei-Xin Zhu and Xiao-Ping Zheng conceived the study, developed the methods, performed the calculations and formulated the physical interpretation of the results. Qian Zhang, Quan Cheng, Chenghui Niu and Yuzhu Cui revised the manuscript.

\par\smallskip
\noindent\textbf{Competing interests.}\enspace
The authors declare no competing interests.

\par\endgroup

\clearpage
\begingroup
\small
\pdfbookmark[0]{References}{refs}
\bibliographystyle{na_unsrt}
\bibliography{references}

\begin{thebibliography}{99}
\interlinepenalty=10000
\providecommand{\url}[1]{\texttt{#1}}
\providecommand{\apj}{Astrophys. J.}
\providecommand{\apjl}{Astrophys. J. Lett.}

\bibitem{anderson1975pulsar}
Anderson, P.~W. \& Itoh, N. Pulsar glitches and restlessness as a hard
  superfluidity phenomenon. \textit{Nature} \textbf{256}, 25--27 (1975).
  \url{https://doi.org/10.1038/256025a0}.

\bibitem{alpar1984vortexa}
Alpar, M.~A., Anderson, P.~W., Pines, D. \& Shaham, J. Vortex creep and the
  internal temperature of neutron stars. {I}. General theory.
  \textit{Astrophys. J.} \textbf{276}, 325--334 (1984).
  \url{https://doi.org/10.1086/161616}.

\bibitem{link1999pulsar}
Link, B., Epstein, R.~I. \& Lattimer, J.~M. Pulsar constraints on neutron star
  structure and equation of state. \textit{Phys. Rev. Lett.} \textbf{83},
  3362--3365 (1999). \url{https://doi.org/10.1103/PhysRevLett.83.3362}.

\bibitem{pizzochero2011angular}
Pizzochero, P.~M. Angular momentum transfer in {Vela}-like pulsar glitches.
  \textit{Astrophys. J. Lett.} \textbf{743}, L20 (2011).
  \url{https://doi.org/10.1088/2041-8205/743/1/L20}.

\bibitem{pizzochero2017}
Pizzochero, P.~M., Antonelli, M., Haskell, B. \& Seveso, S. Constraints on
  pulsar masses from the maximum observed glitch. \textit{Nat. Astron.}
  \textbf{1}, 0134 (2017). \url{https://doi.org/10.1038/s41550-017-0134}.

\bibitem{j1906_2026}
Vleeschower, L. et~al. Long-term timing of the relativistic binary {PSR
  J1906+0746}. \textit{Mon. Not. R. Astron. Soc.} \textbf{546}, stag264 (2026).
  \url{https://doi.org/10.1093/mnras/stag264}.

\bibitem{fuentes2017glitch}
Fuentes, J.~R. et~al. The glitch activity of neutron stars. \textit{Astron.
  Astrophys.} \textbf{608}, A131 (2017).
  \url{https://doi.org/10.1051/0004-6361/201731519}.

\bibitem{montoli2021statistical}
Montoli, A., Antonelli, M., Haskell, B. \& Pizzochero, P. Statistical estimates
  of the pulsar glitch activity. \textit{Universe} \textbf{7}, 8 (2021).
  \url{https://doi.org/10.3390/universe7010008}.

\bibitem{montoli2020role}
Montoli, A., Antonelli, M. \& Pizzochero, P.~M. The role of mass, equation of
  state, and superfluid reservoir in large pulsar glitches. \textit{Mon. Not.
  R. Astron. Soc.} \textbf{492}, 4837--4846 (2020).
  \url{https://doi.org/10.1093/mnras/staa149}.

\bibitem{middleditch2006predicting}
Middleditch, J., Marshall, F.~E., Wang, Q.~D., Gotthelf, E.~V. \& Zhang, W.
  Predicting the starquakes in {PSR J0537$-$6910}. \textit{Astrophys. J.}
  \textbf{652}, 1531--1546 (2006). \url{https://doi.org/10.1086/508736}.

\bibitem{antonopoulou2018pulsar}
Antonopoulou, D., Espinoza, C.~M., Kuiper, L. \& Andersson, N. Pulsar
  spin-down: the glitch-dominated rotation of {PSR J0537$-$6910}. \textit{Mon.
  Not. R. Astron. Soc.} \textbf{473}, 1644--1655 (2018).
  \url{https://doi.org/10.1093/mnras/stx2429}.

\bibitem{ho2020return}
Ho, W. C.~G. et~al. Return of the {Big Glitcher}: {NICER} timing and glitches
  of {PSR J0537$-$6910}. \textit{Mon. Not. R. Astron. Soc.} \textbf{498},
  4605--4614 (2020). \url{https://doi.org/10.1093/mnras/staa2640}.

\bibitem{fulgenzi2017radio}
Fulgenzi, W., Melatos, A. \& Hughes, B.~D. Radio pulsar glitches as a
  state-dependent {Poisson} process. \textit{Mon. Not. R. Astron. Soc.}
  \textbf{470}, 4307--4329 (2017). \url{https://doi.org/10.1093/mnras/stx1353}.

\bibitem{melatos2018size}
Melatos, A., Howitt, G. \& Fulgenzi, W. Size--waiting-time correlations in
  pulsar glitches. \textit{Astrophys. J.} \textbf{863}, 196 (2018).
  \url{https://doi.org/10.3847/1538-4357/aad228}.

\bibitem{fuentes2019glitch}
Fuentes, J.~R., Espinoza, C.~M. \& Reisenegger, A. Glitch time series and size
  distributions in eight prolific pulsars. \textit{Astron. Astrophys.}
  \textbf{630}, A115 (2019). \url{https://doi.org/10.1051/0004-6361/201935939}.

\bibitem{zhu2024glitches}
Zhu, P.-X. \& Zheng, X.-P. Glitches and glitching clusters in rotation-powered
  pulsars. \textit{Astrophys. J.} \textbf{978}, 49 (2025).
  \url{https://doi.org/10.3847/1538-4357/ad93c9}.

\bibitem{seveso2016}
Seveso, S., Pizzochero, P.~M., Grill, F. \& Haskell, B. Mesoscopic pinning
  forces in neutron star crusts. \textit{Mon. Not. R. Astron. Soc.}
  \textbf{455}, 3952--3967 (2016). \url{https://doi.org/10.1093/mnras/stv2579}.

\bibitem{lorimer2006}
Lorimer, D.~R. et~al. {Arecibo} Pulsar Survey Using {ALFA}. {II}. The young,
  highly relativistic binary pulsar {J1906+0746}. \textit{Astrophys. J.}
  \textbf{640}, 428--434 (2006). \url{https://doi.org/10.1086/499918}.

\bibitem{vanleeuwen2015}
van Leeuwen, J. et~al. The binary companion of young, relativistic pulsar
  {J1906+0746}. \textit{Astrophys. J.} \textbf{798}, 118 (2015).
  \url{https://doi.org/10.1088/0004-637X/798/2/118}.

\bibitem{melatos2008avalanche}
Melatos, A., Peralta, C. \& Wyithe, J. S.~B. Avalanche dynamics of radio pulsar
  glitches. \textit{Astrophys. J.} \textbf{672}, 1103--1118 (2008).
  \url{https://doi.org/10.1086/523349}.

\bibitem{warszawski2011gross}
Warszawski, L. \& Melatos, A. {Gross--Pitaevskii} model of pulsar glitches.
  \textit{Mon. Not. R. Astron. Soc.} \textbf{415}, 1611--1630 (2011).
  \url{https://doi.org/10.1111/j.1365-2966.2011.18803.x}.

\bibitem{ho2015pinning}
Ho, W. C.~G., Espinoza, C.~M., Antonopoulou, D. \& Andersson, N. Pinning down
  the superfluid and measuring masses using pulsar glitches. \textit{Sci. Adv.}
  \textbf{1}, e1500578 (2015). \url{https://doi.org/10.1126/sciadv.1500578}.

\bibitem{alpar1989vortex}
Alpar, M.~A., Cheng, K.~S. \& Pines, D. Vortex creep and the internal
  temperature of neutron stars: linear and nonlinear response to a glitch.
  \textit{Astrophys. J.} \textbf{346}, 823--832 (1989).
  \url{https://doi.org/10.1086/168063}.

\bibitem{chamel2012}
Chamel, N. Neutron conduction in the inner crust of a neutron star in the
  framework of the band theory of solids. \textit{Phys. Rev. C} \textbf{85},
  035801 (2012). \url{https://doi.org/10.1103/PhysRevC.85.035801}.

\bibitem{chamel2017entrainment}
Chamel, N. Entrainment in superfluid neutron-star crusts: Hydrodynamic
  description and microscopic origin. \textit{J. Low Temp. Phys.} \textbf{189},
  328--360 (2017). \url{https://doi.org/10.1007/s10909-017-1815-x}.

\bibitem{ashton2019rotational}
Ashton, G., Lasky, P.~D., Graber, V. \& Palfreyman, J. Rotational evolution of
  the {Vela} pulsar during the 2016 glitch. \textit{Nat. Astron.} \textbf{3},
  1143--1148 (2019). \url{https://doi.org/10.1038/s41550-019-0844-6}.

\bibitem{graber2018glitch}
Graber, V., Cumming, A. \& Andersson, N. Glitch rises as a test for rapid
  superfluid coupling in neutron stars. \textit{Astrophys. J.} \textbf{865}, 23
  (2018). \url{https://doi.org/10.3847/1538-4357/aad776}.

\bibitem{andersson2012pulsar}
Andersson, N., Glampedakis, K., Ho, W. C.~G. \& Espinoza, C.~M. Pulsar
  glitches: The crust is not enough. \textit{Phys. Rev. Lett.} \textbf{109},
  241103 (2012). \url{https://doi.org/10.1103/PhysRevLett.109.241103}.

\bibitem{chamel2013crustal}
Chamel, N. Crustal entrainment and pulsar glitches. \textit{Phys. Rev. Lett.}
  \textbf{110}, 011101 (2013).
  \url{https://doi.org/10.1103/PhysRevLett.110.011101}.

\bibitem{piekarewicz2014pulsar}
Piekarewicz, J., Fattoyev, F.~J. \& Horowitz, C.~J. Pulsar glitches: The crust
  may be enough. \textit{Phys. Rev. C} \textbf{90}, 015803 (2014).
  \url{https://doi.org/10.1103/PhysRevC.90.015803}.

\bibitem{delsate2016giant}
Delsate, T. et~al. Giant pulsar glitches and the inertia of neutron star
  crusts. \textit{Phys. Rev. D} \textbf{94}, 023008 (2016).
  \url{https://doi.org/10.1103/PhysRevD.94.023008}.

\bibitem{espinoza2011study}
Espinoza, C.~M., Lyne, A.~G., Stappers, B.~W. \& Kramer, M. A study of 315
  glitches in the rotation of 102 pulsars. \textit{Mon. Not. R. Astron. Soc.}
  \textbf{414}, 1679--1704 (2011).
  \url{https://doi.org/10.1111/j.1365-2966.2011.18503.x}.

\bibitem{basu2022jodrell}
Basu, A. et~al. The {Jodrell Bank} glitch catalogue: 106 new rotational
  glitches in 70 pulsars. \textit{Mon. Not. R. Astron. Soc.} \textbf{510},
  4049--4062 (2022). \url{https://doi.org/10.1093/mnras/stab3336}.

\bibitem{lower2021}
Lower, M.~E. et~al. The impact of glitches on young pulsar rotational
  evolution. \textit{Mon. Not. R. Astron. Soc.} \textbf{508}, 3251--3274
  (2021). \url{https://doi.org/10.1093/mnras/stab2678}.

\bibitem{weltevrede2010}
Weltevrede, P. et~al. Pulsar timing with the {Parkes} radio telescope for the
  {Fermi} mission. \textit{Publ. Astron. Soc. Aust.} \textbf{27}, 64--75
  (2010). \url{https://doi.org/10.1071/AS09054}.

\bibitem{yu2013detection}
Yu, M. et~al. Detection of 107 glitches in 36 southern pulsars. \textit{Mon.
  Not. R. Astron. Soc.} \textbf{429}, 688--724 (2013).
  \url{https://doi.org/10.1093/mnras/sts366}.

\bibitem{potekhin2013}
Potekhin, A.~Y., Fantina, A.~F., Chamel, N., Pearson, J.~M. \& Goriely, S.
  Analytical representations of unified equations of state for neutron-star
  matter. \textit{Astron. Astrophys.} \textbf{560}, A48 (2013).
  \url{https://doi.org/10.1051/0004-6361/201321697}.

\bibitem{pearson2018}
Pearson, J.~M. et~al. Unified equations of state for cold non-accreting neutron
  stars with {Brussels--Montreal} functionals -- {I}. Role of symmetry energy.
  \textit{Mon. Not. R. Astron. Soc.} \textbf{481}, 2994--3026 (2018).
  \url{https://doi.org/10.1093/mnras/sty2413}.

\bibitem{pearson2019erratum}
Pearson, J.~M. et~al. Erratum: Unified equations of state for cold
  non-accreting neutron stars with {Brussels--Montreal} functionals. {I}. Role
  of symmetry energy. \textit{Mon. Not. R. Astron. Soc.} \textbf{486}, 768
  (2019). \url{https://doi.org/10.1093/mnras/stz800}.

\bibitem{compose2022}
{CompOSE Core Team} et~al. {CompOSE} reference manual. \textit{Eur. Phys. J. A}
  \textbf{58}, 221 (2022).
  \url{https://doi.org/10.1140/epja/s10050-022-00847-y}.

\bibitem{almirante2026}
Almirante, G., Kaskitsi, T. \& Urban, M. Superfluid fraction in the crystal
  phase of the inner crust of neutron stars. \textit{Phys. Rev. C}
  \textbf{114}, 015802 (2026). \url{https://doi.org/10.1103/v5mk-9pb4}.

\bibitem{hartle1967}
Hartle, J.~B. Slowly rotating relativistic stars. {I}. Equations of structure.
  \textit{Astrophys. J.} \textbf{150}, 1005--1029 (1967).
  \url{https://doi.org/10.1086/149400}.

\bibitem{hartle1968}
Hartle, J.~B. \& Thorne, K.~S. Slowly rotating relativistic stars. {II}. Models
  for neutron stars and supermassive stars. \textit{Astrophys. J.}
  \textbf{153}, 807--834 (1968). \url{https://doi.org/10.1086/149707}.

\bibitem{antonelli2018gr}
Antonelli, M., Montoli, A. \& Pizzochero, P.~M. Effects of general relativity
  on glitch amplitudes and pulsar mass upper bounds. \textit{Mon. Not. R.
  Astron. Soc.} \textbf{475}, 5403--5416 (2018).
  \url{https://doi.org/10.1093/mnras/sty130}.

\bibitem{sourie2017}
Sourie, A., Chamel, N., Novak, J. \& Oertel, M. Global numerical simulations of
  the rise of vortex-mediated pulsar glitches in full general relativity.
  \textit{Mon. Not. R. Astron. Soc.} \textbf{464}, 4641--4657 (2017).
  \url{https://doi.org/10.1093/mnras/stw2613}.

\end{thebibliography}
\endgroup
\clearpage
\section*{Extended Data}
\pdfbookmark[0]{Extended Data}{extended}
\setcounter{figure}{0}
\renewcommand{\thefigure}{\arabic{figure}}
\renewcommand{\theHfigure}{ED.\arabic{figure}}
\captionsetup[figure]{name=Extended Data Fig.}

\begin{table}[H]
\centering
\captionsetup{name=Extended Data Table}
\caption{\textbf{Reference diagnostics at the selected event scales.}
$N$ is the number of measured positive sizes; $k$ counts mergers and $m$ counts complete within-segment forward pairs. The forward Spearman coefficient $\rho_+$ is descriptive. The waiting-time fit is $T_+[\mathrm d]=\alpha S+\beta_{\rm fit}$, with $S=10^9s$ and a free intercept. $G_\alpha$ uses the adopted secular spin-down proxy, and $H_{\rm eff}$ uses the cycle-mean loading prescription for the selected effective events. $s_{\max}^{\rm sel}$ is the largest effective release. Excess is $100(H_{\rm eff}/s_{\max}^{\rm sel}-1)$, calculated before rounding.}
\label{tab:diagnostics}
\begingroup
\small
\renewcommand{\arraystretch}{1.18}
\setlength{\tabcolsep}{3.6pt}
\begin{tabular}{lrrrrrrrrrr}
\toprule
Pulsar & $N$ & $k$ & $m$ & $\rho_+$ & $\alpha$ & $\beta_{\rm fit}$ & $G_\alpha$ & $H_{\rm eff}$ & $s_{\max}^{\rm sel}$ & Excess\\
 & & & & & (d/$S$) & (d) & (\%) & ($10^{-6}$) & ($10^{-6}$) & (\%)\\
\midrule
J0205+6449 & 9 & 2 & 6 & 0.943 & 0.430 & 272.3 & 0.914 & 4.77 & 3.8 & 25.4\\
J0537$-$6910 & 65 & 0 & 63 & 0.940 & 0.320 & 22.1 & 1.12 & 0.968 & 0.687 & 40.8\\
J0835$-$4510 & 26 & 4 & 21 & 0.652 & 0.350 & 293.7 & 2.36 & 3.77 & 3.1004 & 21.5\\
J1048$-$5832 & 12 & 1 & 10 & 0.842 & 0.534 & 522.5 & 2.80 & 5.55 & 4.078 & 36.1\\
J1341$-$6220 & 33 & 2 & 30 & 0.762 & 0.276 & 198.1 & 3.20 & 1.89 & 1.7097 & 10.5\\
J1413$-$6141 & 14 & 0 & 13 & 0.819 & 0.524 & 213.1 & 1.89 & 3.25 & 2.4098 & 34.8\\
J1740$-$3015 & 38 & 18 & 19 & 0.647 & 0.662 & 383.7 & 2.27 & 3.66 & 2.81 & 30.3\\
J1801$-$2304 & 15 & 0 & 14 & 0.714 & 1.77 & 523.3 & 2.41 & 0.857 & 0.6467 & 32.5\\
J2229+6114 & 9 & 0 & 8 & 0.786 & 0.530 & 452.9 & 1.46 & 1.34 & 1.2236 & 9.5\\
\bottomrule
\end{tabular}
\endgroup
\end{table}
\vspace{8pt}
\begin{figure}[H]
\centering
\includegraphics[width=\linewidth]{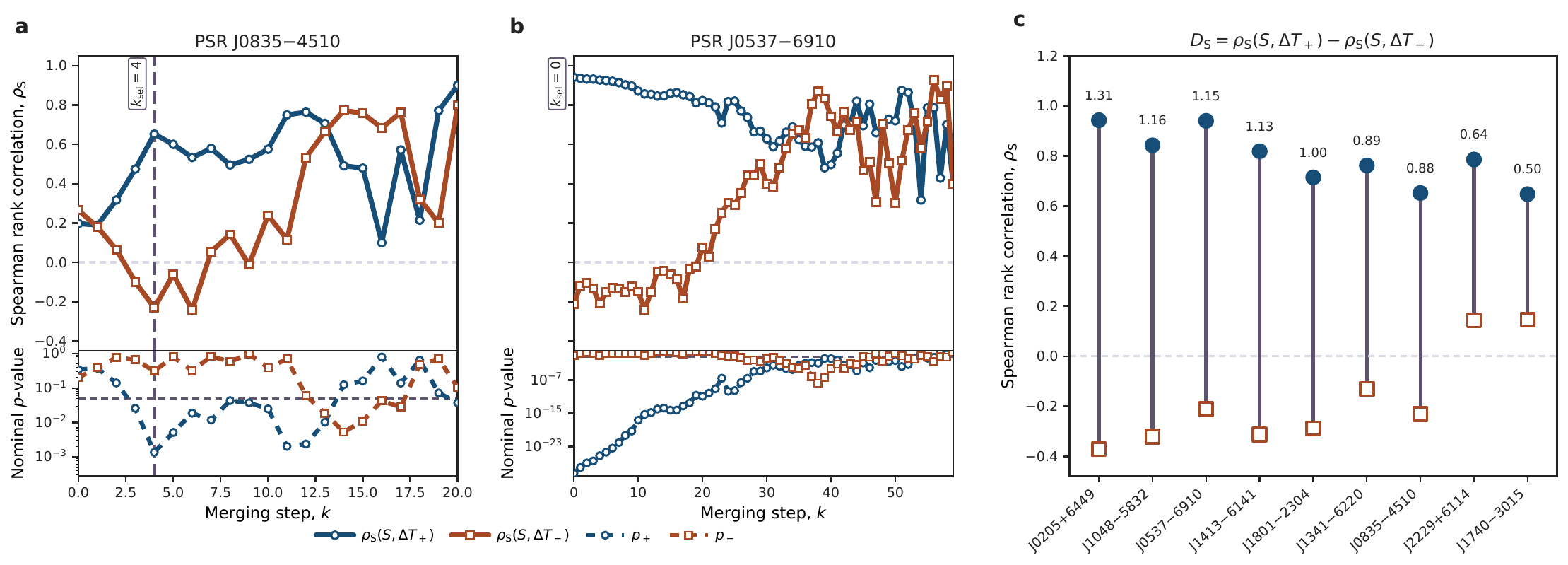}
\caption{\textbf{Scale selection and directional size--waiting-time associations.}
\textbf{a,b}, Forward and backward Spearman coefficients along the deterministic merging paths for Vela and J0537$-$6910. Lower panels give two-sided nominal probabilities; horizontal lines mark $P=0.05$. Vertical dashed lines mark the scale selected by the forward $Q_+$ criterion.
\textbf{c}, Both directional coefficients at the selected scales for all nine sources, ordered by their difference. Both directions use the same scale, but scale selection optimises the forward statistic. The nominal probabilities and directional differences are descriptive and are not calibrated against the complete sample- and scale-selection procedure. Complete forward-pair counts are listed in Extended Data Table~\ref{tab:diagnostics}.}
\label{fig:edcorrelation}
\end{figure}
\clearpage
\begin{figure}[H]
\centering
\includegraphics[width=\linewidth]{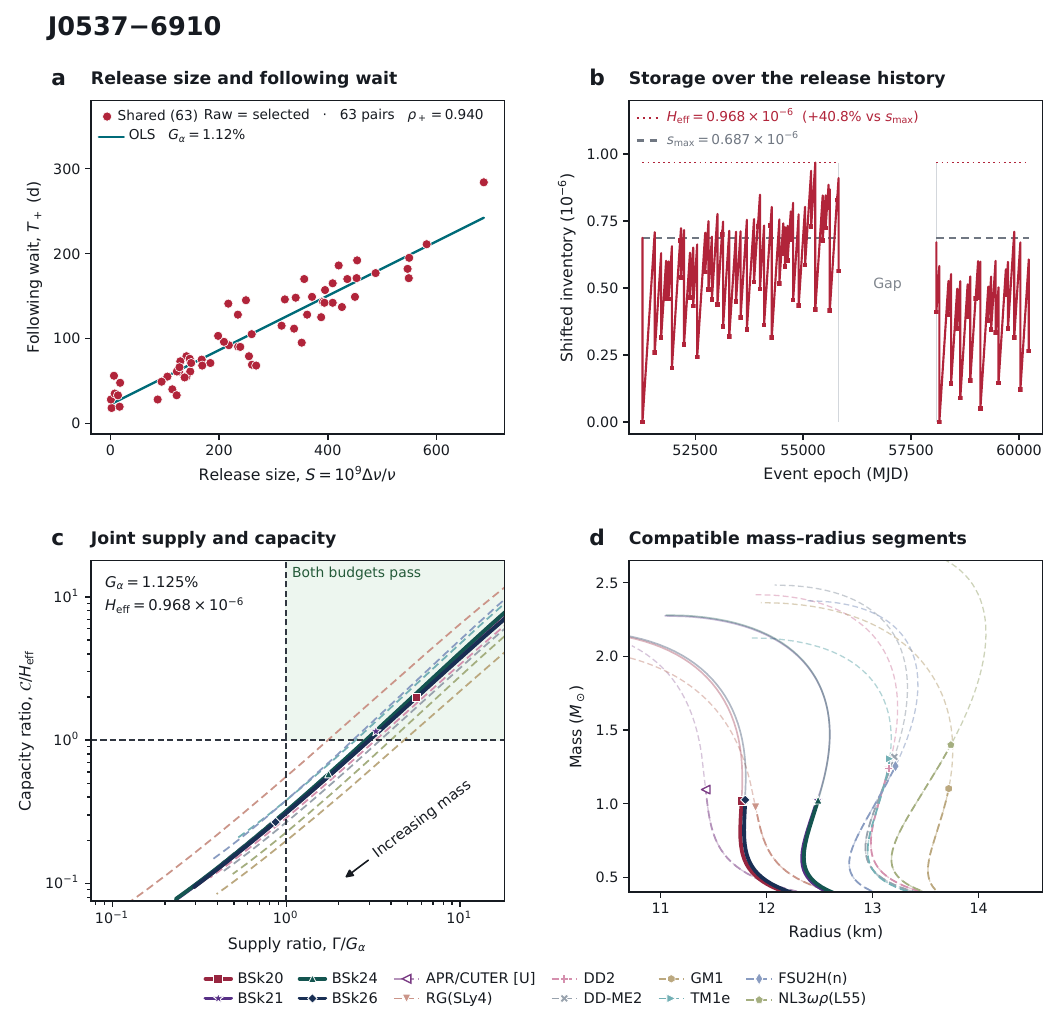}
\caption{\textbf{Storage limits the upper compatible mass for J0537$-$6910.}
\textbf{a}, All 63 consecutive-event pairs fall within a monitoring window. The original and selected records coincide at $k=0$ (red circles). The fitted slope yields $G_\alpha=1.12\%$ under the restoration assumptions in Methods. \textbf{b}, Two thin vertical lines bound the monitoring gap. Each window has its own inventory zero. The larger span gives $H_{\rm eff}=9.68\times10^{-7}$, 40.8\% above the largest selected release ($s_{\max}=6.87\times10^{-7}$). \textbf{c,d}, All twelve reference sequences reach the capacity boundary first (\textbf{c}). Their upper mass endpoints (\textbf{d}) include $1.021\,M_\odot$ for BSk21 and $1.398\,M_\odot$ for NL3$\omega\rho$(L55). Shading, line styles and symbols follow Fig.~\ref{fig:vela}.}
\label{fig:edj0537}
\end{figure}
\clearpage
\begin{figure}[H]
\centering
\includegraphics[width=\linewidth]{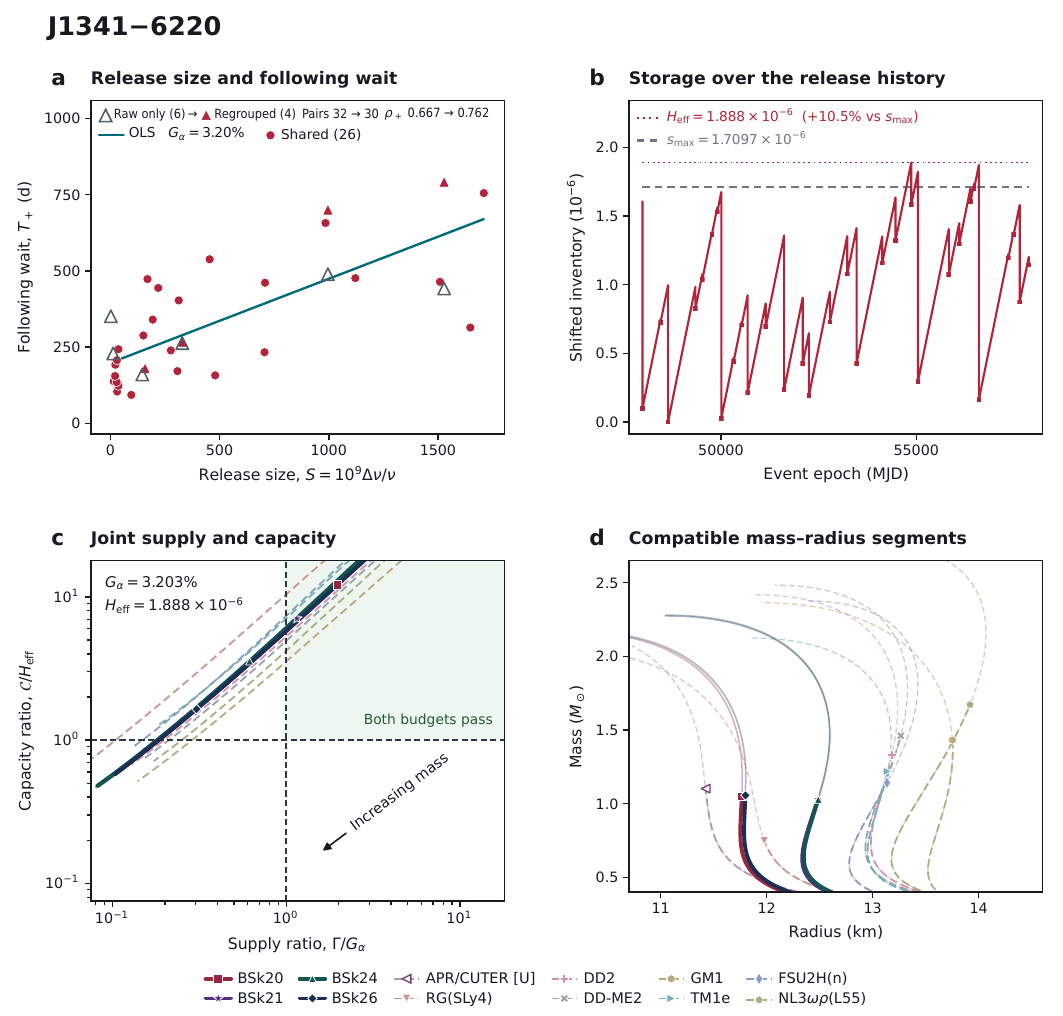}
\caption{\textbf{Replenishment limits the upper compatible mass for J1341$-$6220.}
\textbf{a}, The adopted record contains 33 measured glitch sizes. Two mergers leave 30 complete forward pairs at the selected scale. Twenty-six pairs are shared between scales, six occur only in the original record and four are newly formed. The fitted slope gives $G_\alpha=3.20\%$. \textbf{b}, The specified loading history requires $H_{\rm eff}=1.89\times10^{-6}$, 10.5\% above the largest effective release ($s_{\max}=1.7097\times10^{-6}$). \textbf{c,d}, All twelve reference sequences reach the loading-response boundary first (\textbf{c}). Their upper compatible masses range from $0.748$ to $1.672\,M_\odot$ (\textbf{d}), depending on the EOS and reservoir prescription. Shading, line styles and symbols follow Fig.~\ref{fig:vela}.}
\label{fig:edj1341}
\end{figure}

\end{document}